# Spin-state engineering of ambient superoxide centers in cobalt acetylacetonate matrices

Roberteau D. Harris, Meghan A. Seibel, Kate Jeske, and Rakhim R. Rakhimov[a)]

Department of Chemistry & Center for Materials Research, Norfolk State University, Norfolk, Virginia 23504, USA

[a)]Author to whom correspondence should be addressed: rrakhim@nsu.edu

## Abstract

The room-temperature stabilization of localized molecular spins within rigid crystalline frameworks remains a central challenge in chemical physics and molecular magnetism. While monomeric Co(III)–O–O• complexes have historically been observable only at cryogenic temperatures ($\leq$ 77 K) due to rapid bimolecular decomposition in fluid solution, we demonstrate two physical-chemical pathways to trap ambient-stable superoxide ($O_2^{\bullet-}$) spin centers at 295 K within a solid-state cobalt acetylacetonate [$Co(acac)_3$] matrix. First, a wet Fenton-like reaction starting from divalent $Co(acac)_2$ and aqueous hydrogen peroxide generates $O_2$-supersaturated conditions and transient $(acac)_2Co(III)–O–O\bullet$ intermediates captured mid-flight via rapid thermal crystallization before collapsing into diamagnetic $Co(acac)_3$. Second, a solvent-free mechanochemical approach utilizes metallic zinc powder to drive an interfacial solid-state reduction of $Co(acac)_3$, creating coordinatively unsaturated Co(II) sites that instantaneously scavenge and lock atmospheric $O_2$. Room-temperature (295 K) continuous-wave X-band electron paramagnetic resonance (EPR) spectroscopy confirms solid-state spin capture by resolving a characteristic $^{59}Co$ ($I = 7/2$) hyperfine octet. Variable-temperature EPR down to 30 K reveals complete invariance of the principal **g**-tensor components and $^{59}Co$ hyperfine splitting constants, demonstrating that the coordination pocket locks the spin center in the static rigid limit even at 295 K. Crucially, the dry mechanochemical route yields higher EPR signal intensity and superior spin purity by eliminating $H_2O_2$-induced matrix defects, solvent-induced g-strain, and fast spin-lattice relaxation pathways, preserving the localized spin state in open air for nearly a year without detectable decay. These results establish solid-state mechanochemical redox manipulation as a solvent-free blueprint for engineering high-density, ambient-stable open-shell centers in coordination matrices.

## I. INTRODUCTION

The solid-state isolation and long-term stabilization of highly reactive molecular spin centers within ambient crystalline hosts remains a fundamental problem at the intersection of chemical physics, magnetic resonance spectroscopy, and molecular magnetism.[1–3] While simple localized $S = 1/2$ diatomic species such as the superoxide radical anion ($O_2^{\bullet-}$) offer ideal, low-dimensional paramagnetic building blocks for studying spin-lattice relaxation, hyperfine interactions, and molecular spin architectures,[4–6] their experimental investigation has long been constrained by extreme thermal instability and rapid bimolecular recombination pathways outside of cryogenic matrices.[7,8]

In conventional solution-phase coordination chemistry, transition-metal superoxo adducts formed via dioxygen binding or peroxide oxidation exist only as fleeting catalytic intermediates that rapidly disproportionate, dimerize into μ-peroxo species, or undergo ligand redistribution into diamagnetic end-products.[7,8] Consequently, EPR detection of discrete monomeric $Co(III)–O–O^{\bullet}$ adducts has historically been restricted to frozen matrices at liquid-nitrogen temperatures (77 K) and below.[7,8] Overcoming this cryogenic bottleneck requires embedding the open-shell complex inside a rigid host lattice capable of suppressing intermolecular diffusion and thermally activated structural relaxation. Here, we demonstrate that a crystalline cobalt acetylacetonate framework acts as a rigid topological cage, stably trapping $O_2^{\bullet-}$ spin centers hyperfine-coupled to a diamagnetic $Co^{3+}$ ($^{59}Co$, I = 7/2) metal center via two distinct non-equilibrium solid-state pathways at room temperature. By contrasting a wet Fenton-like kinetic arrest trajectory against a solvent-free mechanochemical redox reaction, we elucidate how host-lattice rigidity, local spin-lattice relaxation ($T_1$) dynamics, and static rigid-limit confinement preserve localized superoxide spin configurations in open air for nearly a year without detectable radical decay.

## II. EXPERIMENTAL AND SIMULATION DETAILS

All precursor reagents, including cobalt(II) acetylacetonate [$Co(acac)_2$, 99.0% purity], cobalt(III) acetylacetonate [$Co(acac)_3$, 99.9% purity], metallic zinc powder ($Zn^0$ powder, 99.99% purity), and aqueous 3% hydrogen peroxide ($H_2O_2$), were purchased from Sigma-Aldrich and used as received without further purification.

For the wet Fenton-like catalytic trajectory, approximately 0.40 g (1.5 mmol) of $Co(acac)_2$ was combined with 0.1 mL of 3% aqueous $H_2O_2$ in an open glass crucible, triggering immediate gas effervescence and forming a viscous paste. After 2 min of ambient reaction, the mixture was transferred to a warm plate maintained at 60 °C for 1 h to induce rapid thermal crystallization, yielding a dry polycrystalline solid. For the solvent-free mechanochemical route, 0.53 g (1.5 mmol) of $Co(acac)_3$ and 0.10 g (1.5 mmol) of metallic $Zn^0$ powder (1:1 molar ratio) were co-ground manually in an agate mortar and pestle under open ambient laboratory air (295 K) for 3–4 min until a homogeneous powder was obtained. No solvents, liquid-assisted grinding additives, or post-milling thermal annealing steps were applied. To evaluate long-term kinetic stability, both the mechanochemically activated and thermally arrested samples were stored in unsealed glass vials exposed to ambient laboratory air and room light at 295 K, with periodic EPR spectra recorded over nearly a year under identical cavity Q-factor and microwave power conditions.

Room-temperature (295 K) and 30 K continuous-wave (CW) X-band EPR spectra were acquired on a Bruker EMX-Plus spectrometer operating at $\nu$ = 9.85 GHz using 4 mm quartz EPR tubes, 100 kHz field modulation, 0.5 G modulation amplitude, and incident microwave powers of 2 mW and 20 mW. Variable-temperature X-band EPR measurements were carried out down to 30 K to assess motional averaging and thermal stability of the spin-Hamiltonian parameters. Quantum mechanical spectral simulations of the solid-state powder spectra were performed at $\nu$ = 9.85 GHz using the EasySpin toolbox,[12] incorporating anisotropic **g**-tensors, $^{59}Co$ ($I$ = 7/2) hyperfine coupling tensors, and anisotropic g-, A-, and H-strain broadening distributions.

## III. RESULTS AND DISCUSSION

### A. Wet Fenton-Like Catalytic Arrest and Differential Power-Saturation Filtering

We first examined the formation of the spin-trapped state via a liquid-phase, chemical-potential-driven Fenton-like catalytic trajectory starting from divalent $Co(acac)_2$ and aqueous $H_2O_2$. In conventional fluid-phase oxidation, $Co(acac)_2$ reacts with $H_2O_2$ to yield diamagnetic, EPR-silent $Co(acac)_3$ as the thermodynamic end-product via transient superoxo intermediates that rapidly decay through bimolecular recombination. During our multiphase solid–liquid–gas reaction, catalytic disproportionation of $H_2O_2$ generates vigorous $O_2$ effervescence within the viscous paste ($2H_2O_2 \rightarrow 2H_2O + O_2\uparrow$), creating an $O_2$-supersaturated microenvironment alongside ambient atmospheric oxygen. Coordinatively unsaturated $Co(acac)_2$ sites bind this molecular $O_2$ via inner-sphere electron transfer to form transient $(acac)_2Co(III)$– $O–O^{\bullet}$ complexes, which are arrested mid-flight within the solidifying $Co(acac)_3$ host lattice upon thermal crystallization at 60 °C before collapsing into the diamagnetic $Co(acac)_3$ sink:[7,8]

$$Co(acac)_2 + O_2 \text{ (from } H_2O_2 \text{ / air)} \rightarrow (acac)_2Co(III)–O–O^{\bullet} \rightarrow \text{unquenched decay to } Co(acac)_3 \tag{1}$$

Under low incident microwave power (2 mW), the 295 K X-band EPR spectrum of the dried catalytic product confirms mid-flight spin capture within the newly crystallized $Co(acac)_3$ lattice, but reveals a composite, two-component signal (Fig. 1, red trace). A sharp, isotropic $S = 1/2$ secondary radical feature lacking hyperfine structure sits directly adjacent to and overlaps with the broader cobalt-coupled resonance envelope. From a solid-state perspective, this secondary population represents a localized, matrix-isolated defect state trapped within the organic acetylacetonate lattice, generated via secondary hydroxyl ($HO^{\bullet}$) radical attack during Fenton cycling.

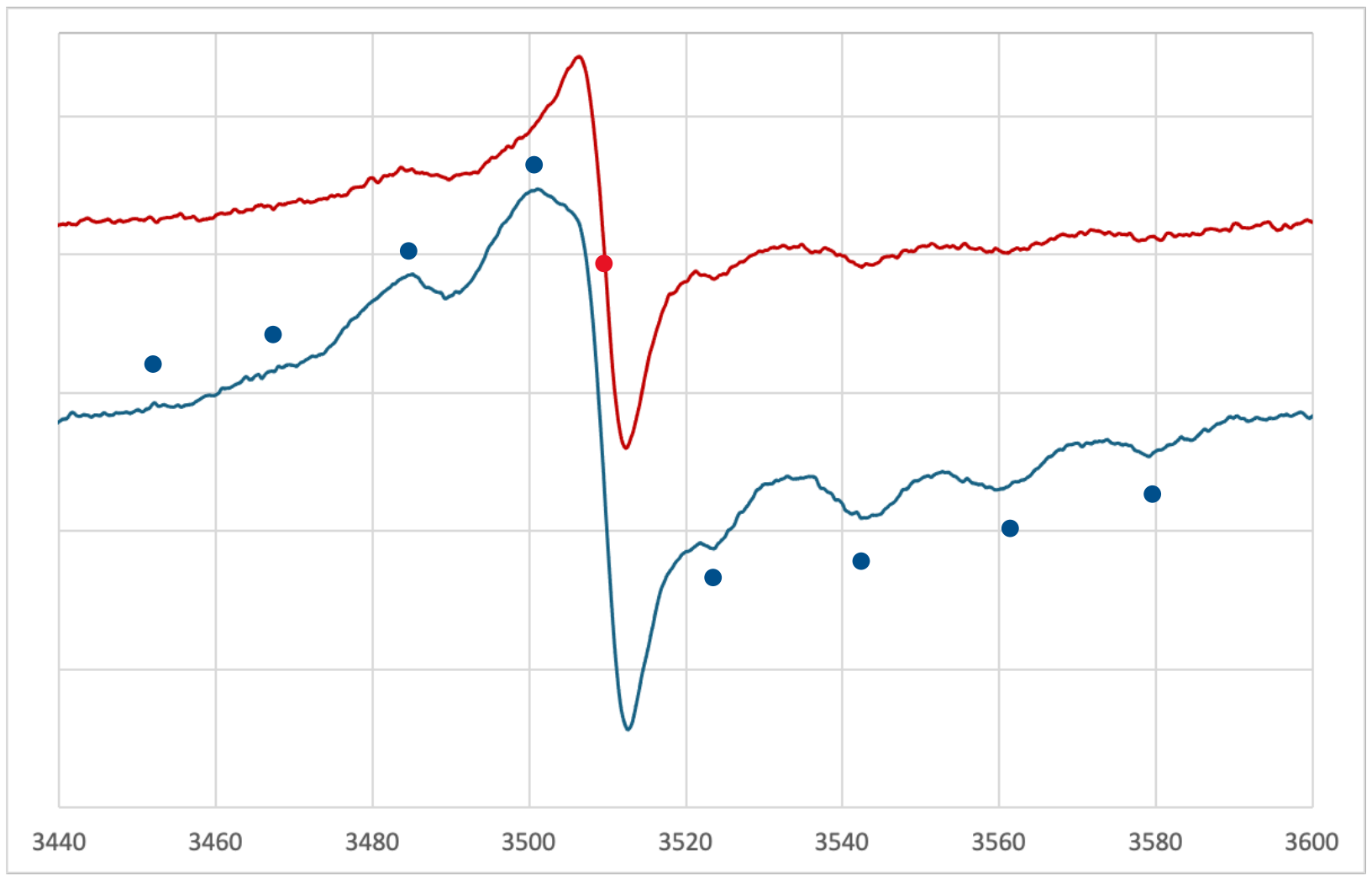

Magnetic field, G

**FIG. 1.** Room-temperature X-band EPR spectra of the dried catalytic framework demonstrating dynamic spin-state filtering of overlapping defect phases via differential power saturation. At a lower microwave power of 2 mW (red line), the multiphase solid-liquid-gas Fenton-like synthesis produces a composite profile, displaying a sharp, isotropic matrix defect signal (marked with red dot) sitting directly between the broader $(acac)_2Co(III)–O–O^{\bullet}$ hyperfine lines. When the microwave power is increased to 20 mW, the uncoupled matrix defect undergoes prominent power saturation and decreases significantly in relative intensity, allowing the inner-sphere $(acac)_2Co(III)–O–O^{\bullet}$ signature and its characteristic eight-line $^{59}Co$ ($I = 7/2$) hyperfine splitting envelope (marked with blue dots) to dominate the spectrum (blue line).

To resolve these coexisting spin populations, we exploited their distinct spin-lattice relaxation dynamics ($T_1$) by tracking their response to elevated microwave power.[9] Whereas the inner-sphere $(acac)_2Co(III)–O–O^{\bullet}$ center exhibits high resilience to power saturation due to strong spin-orbit coupling to the heavy transition-metal core,[8] the uncoupled organic matrix defect undergoes rapid, low-threshold saturation because of its weak coupling to the lattice phononic bath. As shown in Fig. 1 (blue trace), increasing the microwave power from 2 mW to 20 mW drives a pronounced, selective attenuation of the uncoupled matrix defect signal relative to the robust $(acac)_2Co(III)–O–O^{\bullet}$ lines. This differential power saturation acts as a dynamic spectroscopic filter, cleanly exposing the eight-line hyperfine splitting multiplet arising from nuclear coupling to the adjacent $^{59}Co$ ($I = 7/2$) nucleus.[8] This relaxation-filtering behavior confirms that the trapped superoxide radical is directly coordinated within the inner sphere of a diamagnetic $Co^{3+}$ site, where efficient spin-lattice energy dissipation prevents power-induced saturation at room temperature.

## B. Solvent-Free Mechanochemical Synthesis, Thermodynamic Mechanism, and Spin-Hamiltonian Analysis

While the liquid-phase Fenton-like route generates diffusible $HO^{\bullet}$ byproducts that introduce overlapping matrix defects, bypassing the liquid phase and $H_2O_2$ entirely via a strain-driven, solid–gas mechanochemical trajectory achieves superior spin purity.[10,11] Co-grinding crystalline $Co(acac)_3$ with metallic $Zn^0$ powder under open-air conditions drives a localized interfacial single-electron transfer coupled with ligand abstraction and instantaneous dioxygen fixation:

$$Co(acac)_3 + ½Zn^0 + O_2 \rightarrow (acac)_2Co(III)–O–O^{\bullet} + ½Zn(acac)_2 \tag{2}$$

The mechanochemical transformation of diamagnetic $Co(acac)_3$ into the ambient-stable $(acac)_2Co(III)–O–O^{\bullet}$ radical is governed by coupled interfacial redox thermodynamics and solid-state kinetic trapping (Fig. 2). In its native octahedral state, $Co(acac)_3$ adopts a low-spin $3d^6$ ($S = 0$) configuration with fully occupied $t_{2g}$ orbitals, rendering it coordinatively saturated and chemically inert toward ground-state triplet dioxygen ($^3\Sigma_g^-$ $O_2$). Mechanical shearing with metallic $Zn^0$ powder disrupts the native passivating ZnO surface layer and initiates an exergonic solid-state electron transfer driven by the large electrochemical driving force between metallic zinc ($E°(Zn^{2+}/Zn^0) = −0.76$ V vs. SHE) and the Co(III)/Co(II) acetylacetonate redox couple:

$$2\ Co(acac)_3 + Zn^0 \rightarrow 2\ Co(acac)_2 + Zn(acac)_2 \quad (\Delta G° < 0) \tag{3}$$

The high chelation and lattice formation stability of diamagnetic $Zn(acac)_2$ acts as a thermodynamic sink that abstracts one $acac^-$ ligand per cobalt center while simultaneously serving as an inert spatial diluent that suppresses intermolecular dipolar broadening. This ligand abstraction generates coordinatively unsaturated, open-shell $Co(acac)_2$ ($3d^7$) intermediates, lifting the spin-forbidden barrier to dioxygen binding and enabling spontaneous $O_2$ coordination followed by intramolecular electron transfer from the Co(II) $d_z{}^2$ orbital into the antibonding $\pi^*$ orbital of $O_2$ to lock the doublet $(acac)_2Co(III)–O–O^{\bullet}$ ($S = 1/2$) adduct in an end-on ($\eta^1$) bent coordination geometry.[7,8] Crucially, whereas analogous cobalt–superoxide species in liquid solution rapidly decay via bimolecular dimerization into EPR-silent μ-peroxo bridges ($Co(III)–O_2^{2-}–Co(III)$) or suffer entropically driven $O_2$ loss ($T\Delta S < 0$), the surrounding solid $Co(acac)_3/Zn(acac)_2$ matrix imposes high diffusive and steric activation barriers ($\Delta G^{\ddagger}_{dim}$, $\Delta G^{\ddagger}_{diss}$) that suppress monomer diffusion and kinetically lock the isolated superoxide radical at 295 K. This solvent-free mechanochemical route eliminates the secondary matrix defects observed in the wet synthesis, yielding a pristine, standalone eight-line spectrum directly out of the mortar (Fig. 3, blue trace) with substantially higher integrated EPR signal intensity.

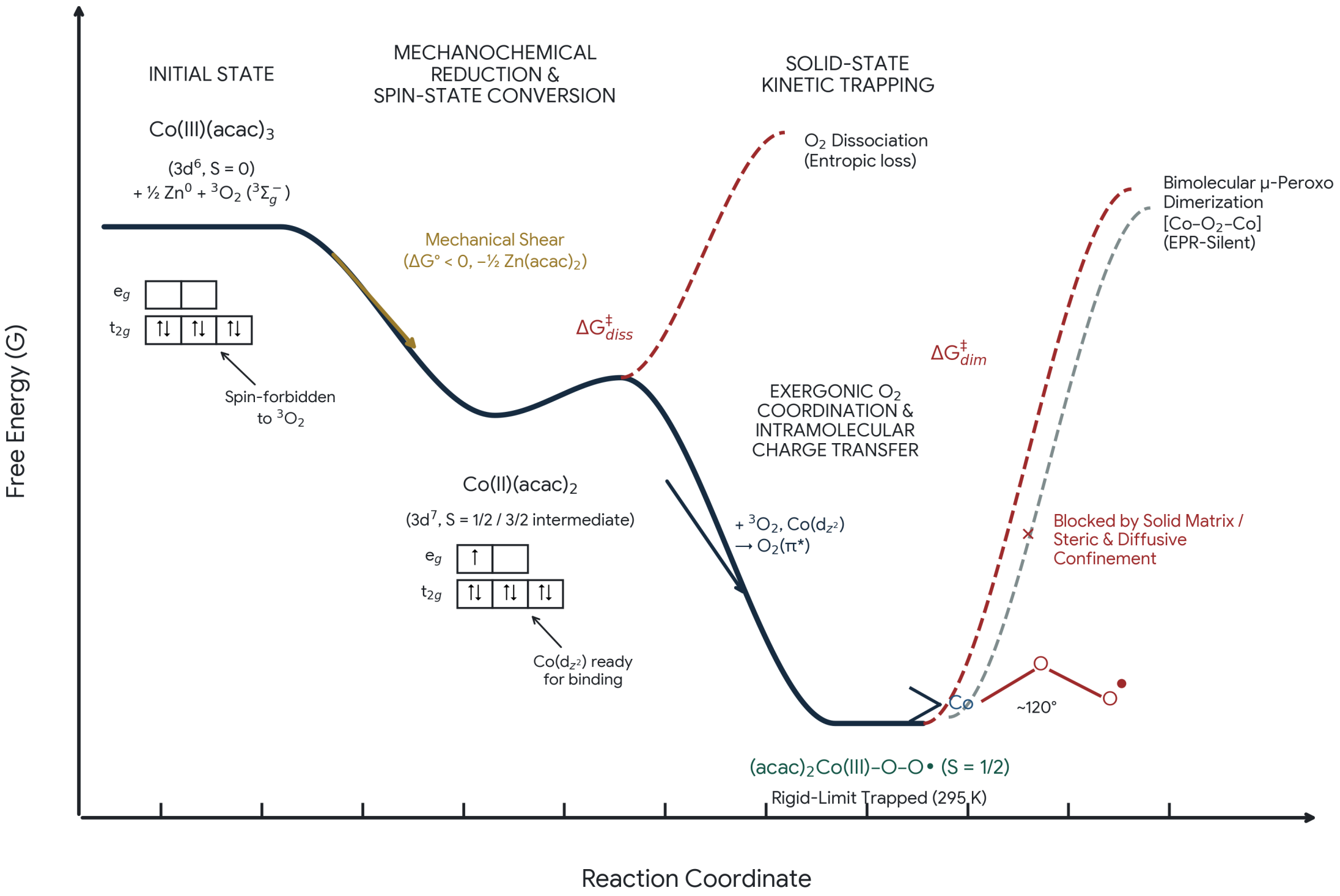

**FIG. 2.** Schematic free-energy and spin-state pathway for the mechanochemical formation and ambient stabilization of the (acac)$_2$Co(III)–O–O• radical. Interfacial electron transfer from mechanically sheared $Zn^0$ to low-spin Co(III)(acac)$_3$ (S = 0), coupled with $acac^-$ abstraction to form Zn(acac)$_2$, provides the thermodynamic driving force ($\Delta G° < 0$) to generate coordinatively unsaturated, open-shell Co(II)(acac)$_2$. Subsequent spin-allowed binding of triplet $^3O_2$ and intramolecular Co($d_z{}^2$) → $O_2(\pi^*)$ charge transfer yields the doublet superoxide adduct (S = 1/2), which is kinetically trapped against both $O_2$ dissociation ($\Delta G^{‡}_{diss}$) and bimolecular μ-peroxo dimerization ($\Delta G^{‡}_{dim}$) by the surrounding solid acetylacetonate host matrix.

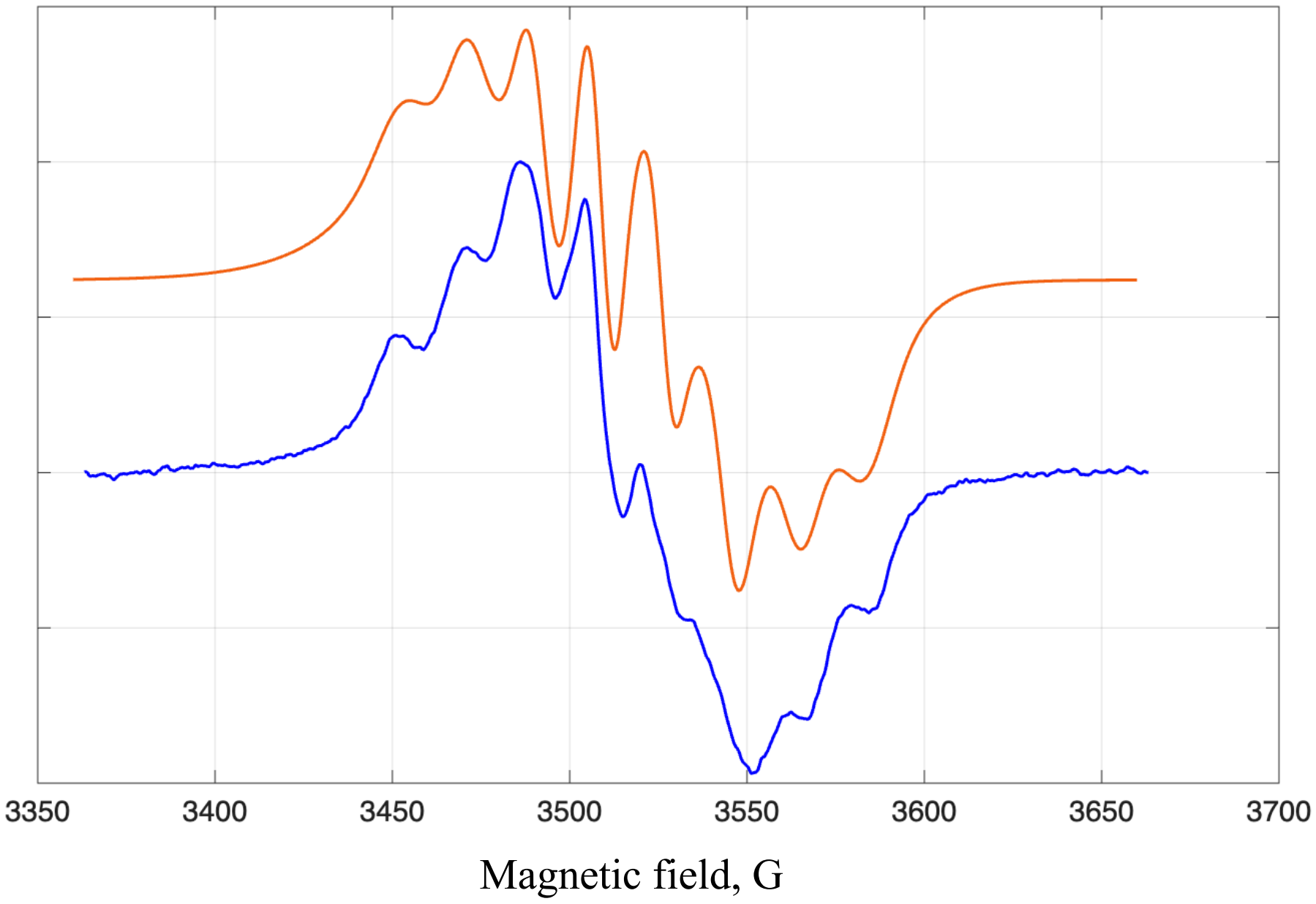

**FIG. 3.** Solvent-free solid–gas mechanochemical synthesis and quantum mechanical validation of the trapped superoxide center. The experimental room-temperature (295 K) X-band EPR spectrum of the open-air $Co(acac)_3$ and zinc powder reaction product (blue line) is compared with the corresponding EasySpin spectral simulation (red line). The cleanly resolved experimental profile demonstrates that the strain-driven solid–gas trajectory suppresses the secondary matrix defects generated in the liquid phase, while the close agreement with the simulation validates a rigidly locked, anisotropic inner-sphere coordination environment.

To quantitatively determine the electronic structure and local coordination geometry of the mechanochemically stabilized center, quantum mechanical powder spectral simulations were performed at $\nu = 9.85$ GHz using EasySpin (Fig. 3, red trace).[12] The close agreement between the experimental spectrum and the simulated profile confirms a highly immobilized, anisotropic $S = 1/2$ superoxide configuration completely free of overlapping defect features. The best-fit spin-Hamiltonian parameters yield a rhombic **g**-tensor ($g_{xx} = 2.0043$, $g_{yy} = 2.0002$, $g_{zz} = 2.0001$) coupled to an axial $^{59}Co$ ($I = 7/2$) nuclear hyperfine tensor ($A_{xx} = 20$ MHz, $A_{yy} = 50.4$ MHz, $A_{zz} = 20$ MHz), modeled with a peak-to-peak linewidth of 5 G alongside anisotropic strain parameters (g-strain = [0.0005, 0.0002, 0.05], A-strain = [8, 10, 20] MHz, and H-strain = [20, 10, 20] MHz). Notably, the minimal in-plane g-strain ($g_{xx}$, $g_{yy}$) relative to the out-of-plane $g_{zz}$ component reflects tight equatorial confinement imposed by the surrounding bidentate acetylacetonate ligands.

Furthermore, variable-temperature EPR measurements from 295 K down to 30 K confirm that the $Co(III)–O_2^{\bullet -}$ center remains strictly in the rigid-limit regime with invariant **g** and $^{59}Co$ hyperfine (**A**) tensors, demonstrating complete steric immobilization and electronic stability within the host matrix (data not shown). The only observable change upon cooling is a modest broadening of the individual hyperfine components, attributable to the suppression of minor local librational averaging and enhanced static dipolar interactions at cryogenic temperatures. Longitudinal EPR monitoring of unsealed samples stored under ambient laboratory air and room light at 295 K confirms that these localized $S = 1/2$ configurations exhibit no detectable signal decay over nearly a year, establishing that rigid crystalline packing effectively dampens the acoustic phonon modes and structural fluctuations responsible for radical recombination.[2,9]

## IV. CONCLUSIONS

We have demonstrated two distinct non-equilibrium solid-state pathways for trapping and stabilizing reactive $O_2^{\bullet -}$ spin centers hyperfine-coupled to a $Co^{3+}$ host within a crystalline acetylacetonate matrix at room temperature, overcoming the classical $\leq 77$ K cryogenic stability barrier of monomeric $Co(III)–O–O^{\bullet}$ complexes. In the wet Fenton-like trajectory starting from $Co(acac)_2$ and $H_2O_2$, rapid thermal crystallization arrests fleeting $(acac)_2Co(III)–O–O^{\bullet}$ catalytic intermediates mid-flight before they collapse into diamagnetic $Co(acac)_3$, while microwave power-saturation filtering cleanly separates the metal-coupled superoxide octet from slower-relaxing organic matrix defects. In contrast, the solvent-free mechanochemical reaction of $Co(acac)_3$ with metallic $Zn^0$ under ambient air bypasses peroxide-derived radical byproducts entirely, yielding a high-purity, standalone $^{59}Co$ hyperfine octet directly out of the mortar. Quantum mechanical EasySpin simulations and variable-temperature EPR down to 30 K confirm that the coordination pocket confines the $S = 1/2$ center in the static rigid limit at 295 K, enabling nearly a year of open-air stability without detectable decay. These findings establish solid-state mechanochemical redox manipulation as a clean, scalable methodology for isolating and studying reactive open-shell coordination intermediates under ambient conditions.

# ACKNOWLEDGMENTS

This work was supported by the Department of Energy through a subaward from Chicago State University (Grant No. DE-SC0025807, "Catalyzing Workforce Diversity in Photocatalytic Energy Science") and by the Graduate Program in Materials Science and Engineering at Norfolk State University.

# AUTHOR DECLARATIONS

## Conflict of Interest

The authors have no conflicts to disclose.

## Author Contributions

Roberteau D. Harris: Investigation (equal); Formal analysis (equal); Data curation (equal); Writing – original draft (equal). Meghan A. Seibel: Investigation (equal); Formal analysis (equal); Data curation (equal); Writing – original draft (equal). Kate Jeske: Investigation (equal); Formal analysis (equal); Validation (equal). Rakhim R. Rakhimov: Conceptualization (lead); Methodology (lead); Supervision (lead); Resources (lead); Funding acquisition (lead); Writing – review & editing (lead).

# DATA AVAILABILITY

The data that support the findings of this study are available from the corresponding author upon reasonable request.